# CN-AEBench: Hourly Atmospheric Environmental Dataset for China (Since 2023) by Fusing Station Monitoring and ECMWF IFS Data

*Shijin Yuan[1], Hongzhou Gu[1], Bin Mu*[1], Xiuzhuo Wei[1], Bo Qin[1], Yan Wang[2], Xiaoyun Qin[1]*

[1]School of Computer Science and Technology, Tongji University, Shanghai 201804, China

[2]Institute of System Software, Shanghai Zhenhua Heavy Industries Co., Ltd., Shanghai 200125, China

Correspondence to: Bin Mu (binmu@tongji.edu.cn)

ABSTRACT Atmospheric and environmental research critically depends on datasets integrating atmospheric and environmental variables to reflect coupled processes, yet existing resources are fragmented across isolated monitoring networks. To address this challenge, we introduce CN-AEBench, a nationwide spatiotemporal dataset for China that fuses observations from 2,267 meteorological stations and 2,579 dual-level environmental stations with data from the ECMWF Integrated Forecasting System (IFS). The dataset employs a robust, element-specific strategy that combines multiple estimation techniques. CN-AEBench provides hourly data for 8 static and 41 dynamic atmospheric-environmental variables, with continuous updates since September 2023. Its flexible three-tier architecture supports diverse research by progressing from quality-controlled observations (L1) to gap-free feature-engineered products (L2) and multi-source fused products (L3). The dataset's physical consistency is validated through rigorous evaluations of spatiotemporal patterns and extreme event characterization. CN-AEBench offers powerful and accessible research support for atmospheric and environmental sciences.

# 1 Introduction

Atmospheric and environmental systems are governed by complex interactions that significantly impact public health and the economy (Hemamalini et al., 2022; Wang et al., 2024). Accurate forecasting, whether via physics-based numerical models or data-driven AI, fundamentally depends on high-quality data to reduce initial-state uncertainties and train robust models (Alotaibi and Nassif, 2024; Baklanov and Zhang, 2020; Chadalavada et al., 2025). Thus, comprehensive atmospheric-environmental data are essential for advancing forecasting capabilities.

However, current resources remain insufficient. While gridded reanalysis products, such as ERA5 (Hersbach et al., 2020) and the Global High-resolution Air Pollutants series (Wei et al., 2023), offer complete spatiotemporal coverage, they rely on model inference which often introduces systematic biases and smooths out local extremes (Ascenso et al., 2024; Glawion et al., 2025; Keune et al., 2025; Wilczak et al., 2024). Similarly, satellite retrievals like TROPOMI and MODIS are frequently hampered by cloud contamination (King et al., 2013; Levy et al., 2013; Xia et al., 2024) and surface-level retrieval uncertainties (Gupta et al., 2016). In contrast, in-situ station observations deliver the most accurate ground truth; yet, existing datasets remain predominantly single-source, outdated, or fragmented (Betancourt et al., 2021; Han et al., 2024; Zhang et al., 2017; Zhu et al., 2023). Specifically in China, atmospheric data from the China Meteorological Administration (CMA) and environmental data from the China National Environmental Monitoring Centre (CNEMC) and provincial agencies are managed separately with limited public access. This fragmentation creates significant barriers to efficient data collection and fusion.

Beyond these data accessibility issues, the fusion process itself is further constrained by the limitations of traditional estimation techniques. Simple interpolation ignores distinct physicochemical characteristics (Jiang et al., 2025), while pure machine learning methods may lack physical consistency (Vandal et al., 2019; Reichstein et al., 2019). Since variables are governed by diverse driving forces—from synoptic transport to local emissions (Fioletov et al., 2023; Yang et al., 2018; Zhang et al., 2025)—hybrid strategies that integrate data-driven models with traditional methods and auxiliary spatiotemporal covariates are required to ensure both physicochemical fidelity and estimation accuracy (Achite et al., 2024; Assiri and Qureshi, 2022; Chao et al., 2021; Jiang et al., 2025; Li et al., 2025; Wei et al., 2023).

In response to these needs, we present CN-AEBench, the first nationwide multi-source atmospheric-environmental station benchmark dataset for China. CN-AEBench systematically fuses observations from 2,267 meteorological stations and 2,579 dual-level environmental stations with ECMWF IFS data. Spanning from September 2023 with continuous hourly updates, the dataset provides 41 dynamic atmospheric-environmental variables and 8 static variables, effectively overcoming the limitations of short-term public data access. The construction of CN-AEBench employs a flexible three-tier (L1 – L3) architecture based on processing depth to accommodate diverse research requirements. To address the distinct physicochemical characteristics, we employ an element-specific synergistic estimation strategy — integrating Inverse Distance Weighting (IDW), Light Gradient Boosting Machine (LightGBM) (Ke et al., 2017), and Geographically Weighted Regression (GWR) (Brunsdon et al., 1996)—to generate spatially aligned and physically coherent environmental records while using physically consistent IFS products as constraints.

To ensure that CN-AEBench can serve as a reliable benchmark rather than a simple data collection, we conduct systematic evaluations from multiple perspectives. These evaluations examine the dataset's physical consistency, spatiotemporal representativeness, regional variability, and ability to capture typical atmospheric-environmental events. The results demonstrate that CN-AEBench preserves realistic meteorological and environmental structures while providing spatially aligned, continuously updated, and research-ready records for China.

The remainder of this paper is organized as follows. Section 2 describes the construction of CN-AEBench, including multi-source data integration, quality control, feature engineering, environmental data imputation, and spatial integration. Section 3 evaluates the physical consistency of the L2 dataset through spatiotemporal analyses, regional correlation analysis, and representative atmospheric-environmental events. Section 4 demonstrates the practical utility of CN-AEBench through WRF-Chem data assimilation experiments, with a focus on particulate matter simulations. Section 5 discusses the main findings, limitations, and future directions, followed by the conclusions.

# 2 CN-AEBench

CN-AEBench systematically integrates multi-source heterogeneous data, comprising 8 static descriptive variables, 15 atmospheric observation variables, 19 IFS variables, and 7 environmental variables (detailed in Tables S1 and S2). As illustrated in the development roadmap (Fig.1), the dataset adopts a three-tier architecture featuring standardized checkpoints at each stage: the reliable quality-controlled L1 dataset; the feature-engineered L2 dataset, which provides gap-free atmospheric series and imputed environmental records in its extended version; and the fully fused L3 dataset that delivers unified atmospheric-environmental data. Spanning from September 2023 with a uniform hourly resolution, the dataset executes daily rolling uploads to the repository (https://github.com/AIWeather126/CN-AEBench) via automated scripts, ensuring timely data availability with approximately 1 – 2 day latency. The specific methodologies for each stage are detailed in the following subsections.

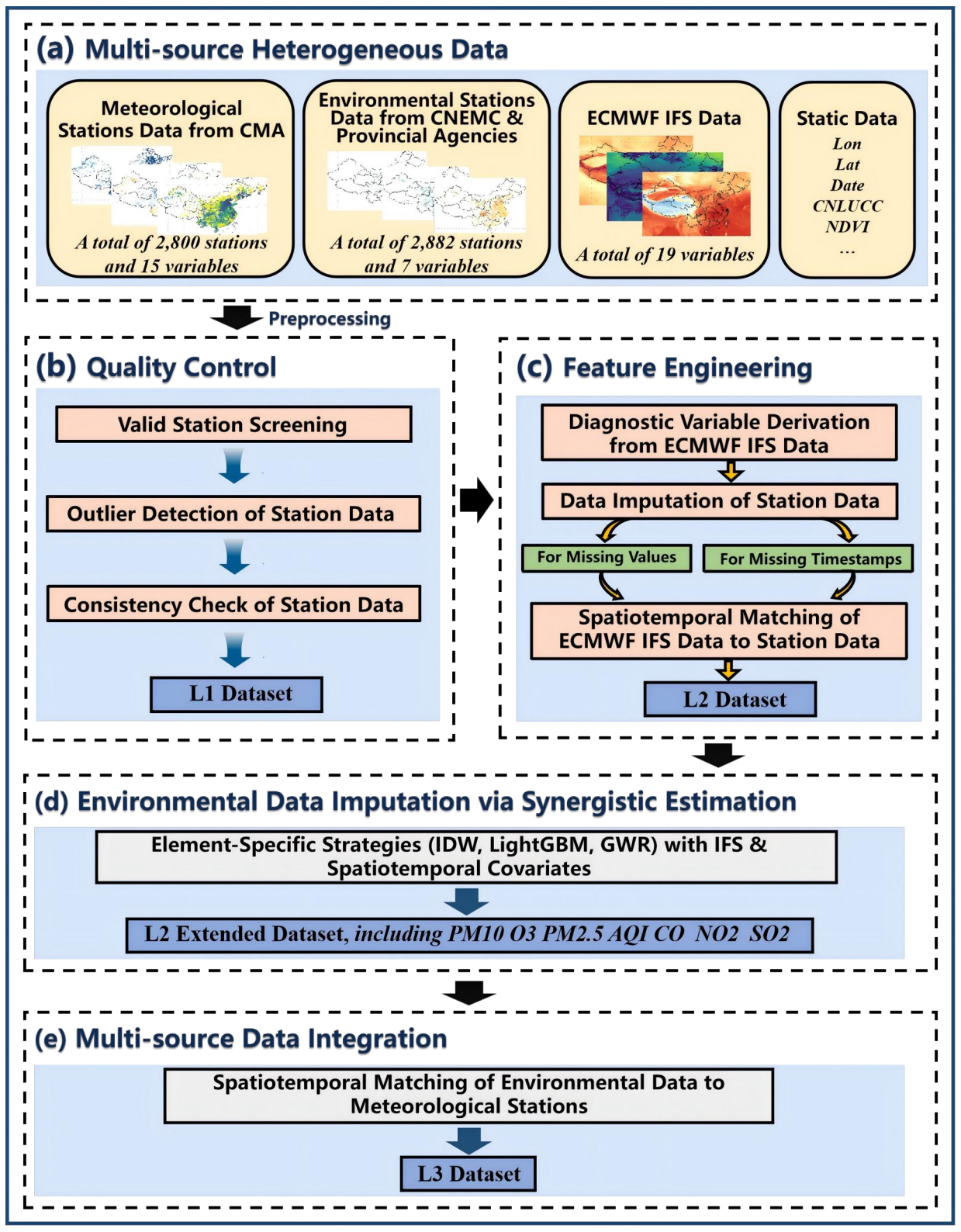

Figure 1: Development roadmap of CN-AEBench. The process consists of five parts: (a) Acquisition and preprocessing of multi-source heterogeneous data, including atmospheric, environmental, ECMWF IFS, and static data; (b) Quality control, featuring valid station

screening, outlier detection, and consistency checks to produce the reliable L1 dataset; (c) Feature engineering, involving diagnostic variable derivation, missing value imputation, and spatiotemporal matching of IFS data to station data to generate the L2 dataset; (d) Environmental data imputation, applying element-specific synergistic estimation strategies based on IDW, LightGBM, and GWR, together with IFS and spatiotemporal covariates, to generate the gap-free L2 extended dataset; and (e) Multi-source data integration, achieved by spatiotemporally matching environmental data to meteorological stations via the same element-specific synergistic estimation strategies to construct the unified L3 dataset.

## 2.1 Multi-source Heterogeneous Data

The raw data integrates four major components, as summarized in Table 1 and illustrated in Fig.1(a). First, atmospheric elements are sourced from the standardized observation network of the CMA, ensuring high measurement accuracy and authoritativeness. Second, environmental elements are sourced from a dual-level monitoring network, originating from the CNEMC and provincial platforms, respectively. Third, ECMWF IFS data are derived from the control member of its ensemble forecasting system. Finally, we incorporate descriptive static variables including station longitude, latitude, elevation, land-use type derived from CNLUCC data, and NDVI from MODIS. The land use types data and NDVI help to characterize the heterogeneity of the underlying surface and the intensity of human activities (He et al., 2022; Yang et al., 2024), facilitating better interpretation and modeling of near-surface meteorology and local effects.

Table 1: Summary of variables in CN-AEBench (detailed specifications are provided in Tables S1 and S2).

| Variable | Description | Variable | Description |
| --- | --- | --- | --- |
| elevation | Station elevation | ec_t2m | IFS 2m air temperature |
| lon | Station longitude | ec_d2m | IFS 2m dew point temperature |
| lat | Station latitude | ec_sp | IFS surface pressure |
| station_province | Province where station is located | ec_msl | IFS mean sea level pressure |
| station_city | City where station is located | ec_u10 | IFS 10m u-component of wind |
| station_id | Station identifier | ec_v10 | IFS 10m v-component of wind |
| type | Land use type at station location | ec_rh | IFS relative humidity (diagnostic variable) |
| ndvi | NDVI value at station location | ec_ws | IFS wind speed (diagnostic variable) |
| ws_2min | 2-minute average wind speed | ec_wd | IFS wind direction (diagnostic variable) |
| ws_10min | 10-minute average wind speed | ec_cbh | IFS cloud base height |
| wd_2min | 2-minute average wind direction | ec_sf | IFS hourly snowfall |
| wd_10min | 10-minute average wind direction | ec_blh | IFS boundary layer height |
| wd_instant | Instantaneous wind direction | ec_fal | IFS forecast albedo |
| ws_instant | Instantaneous wind speed | ec_lcc | IFS low cloud cover |
| vis | Horizontal visibility | ec_mcc | IFS medium cloud cover |
| t | Air temperature | ec_hcc | IFS high cloud cover |
| dt | Dew point temperature | ec_tp | IFS hourly precipitation |
| precipitation | Hourly precipitation | $PM_{2.5}$ | Hourly mean $PM_{2.5}$ concentration |
| rh | Relative humidity | $PM_{10}$ | Hourly mean $PM_{10}$ concentration |
| p | Atmospheric pressure | $SO_2$ | Hourly mean $SO_2$ concentration |
| slp | Sea level pressure | $NO_2$ | Hourly mean $NO_2$ concentration |
| vapor | Vapor pressure | $O_3$ | Hourly mean $O_3$ concentration |
| phenomena | Weather phenomena | CO | Hourly mean CO concentration |
| ec_vis | IFS horizontal visibility | AQI | Real-time AQI value |
| ec_sh2 | IFS 2m specific humidity | | |

To execute the preprocessing stage outlined in Fig.1, we implement a rigorous parsing and standardization process to unify these heterogeneous sources (e.g., Grib, csv, txt). Data are uniformly parsed into a standardized format with stations as units, time as indices, and variables as columns, and all timestamps are parsed to standard hourly intervals in Beijing Time (UTC+8). The resulting collection covers most of China (73°E–135°E, 3.5°N–53.4°N), comprising hourly data from approximately 2,800 meteorological stations, 2,016 national environmental monitoring stations, and 866 provincial environmental stations, along with gridded IFS products at an approximately 9 km spatial resolution.

## 2.2 Quality Control

Recognizing that high-quality data is the cornerstone of successful downstream tasks, we perform quality control for CN-AEBench, as illustrated in Fig.1(b). The procedure consists of three sequential steps to ensure data reliability while preserving observational integrity.

(1) Valid Station Screening. We screen stations based on data completeness, selecting meteorological stations with over 90% valid records to ensure temporal continuity. For environmental data, stations exhibiting prolonged inactivity or persistent anomalies are excluded to guarantee network reliability. Additionally, any stations with missing geographic coordinates undergo expert verification and completion to guarantee spatial accuracy.

(2) Outlier Detection of Station Data. We target values deviating significantly from expected dynamic ranges or exhibiting physical implausibility. By combining statistical methods with domain-specific physical constraints (e.g., removing sentinel values like 9999 or filtering relative humidity > 100%), we systematically identify and eliminate anomalous artifacts.

(3) Consistency Check of Station Data. We identify inter-variable constraint violations (e.g., dew point > temperature or $PM_{2.5}$ > $PM_{10}$). We treat this step as a configurable strategy rather than a mandatory filter. This flexibility allows researchers to either retain raw data characteristics to reflect real-world sensor conditions—benefiting robust modeling—or enforce constraints to ensure the strict physical consistency required for physics-informed applications.

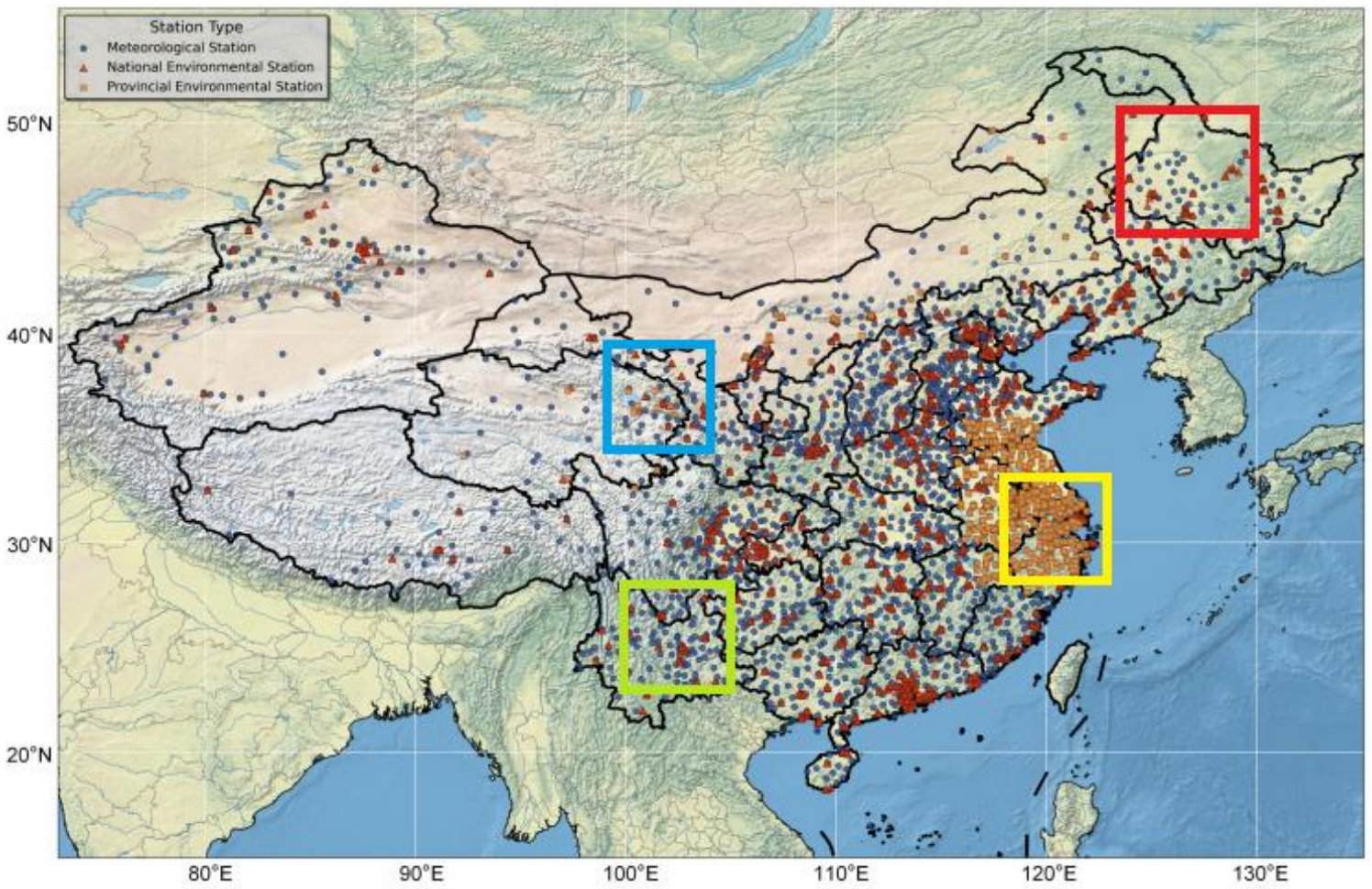

Figure 2. Geographic distribution of the retained stations after quality control. Meteorological stations are shown as blue dots, national environmental monitoring stations as red triangles, and provincial environmental monitoring stations as yellow squares. The four colored boxes indicate the four representative regions selected for evaluation: the Lanzhou Urban Agglomeration in Northwest China, the Kunming Urban Agglomeration in Southwest China, the Harbin Urban Agglomeration in Northeast China, and Shanghai on the eastern coast of China.

Upon completion of these filtering procedures, the dataset retains 2,267 high-quality meteorological stations and 2,579 environmental monitoring stations. The effective spatial distribution of the retained stations after quality control is visualized in Fig.2, where both station types exhibit high density in central and eastern China, with provincial stations concentrated in eastern coastal provinces, aligning with regions of intensive population and industrial activity. Collectively, these quality-controlled observations constitute the foundational L1 dataset, ideally suited for numerical model data assimilation and observation gridding in fundamental research.

## 2.3 Feature Engineering

Building upon the L1 dataset, we proceed with feature engineering to generate the L2 dataset as illustrated in Fig.1(c), comprising three key steps.

(1) Diagnostic Variable Derivation from IFS Data. We align IFS variables with station observations to ensure direct comparability and provide physically consistent data to fill long-duration gaps in observational records. For instance, relative humidity (rh) is calculated using the Clausius-Clapeyron equation and empirical formulas, as shown in Eq. (1).

$$\mathrm{rh} = 0.263 \times \mathrm{p} \times \mathrm{sh} \times \exp\left(\frac{17.67 \times (\mathrm{T} - 273.16)}{\mathrm{T} - 29.65}\right)^{-1}, \tag{1}$$

where p is pressure (Pa), sh is specific humidity (kg kg-1), and T is temperature (K).

IFS total precipitation (ec_tp) and snowfall (ec_sf) are provided as forecast-cycle accumulations. We converted these fields to one-hour accumulations by differencing consecutive forecast steps and recovering cycle-boundary increments from the preceding cycle.

Wind direction and speed are calculated from U-V wind components. Subsequently, units across all data sources are unified; for example, temperature is standardized to degrees Celsius and pressure to hectopascals.

(2)Data Imputation of Station Data. We address two types of missingness. First, structural missingness (absent time steps) is resolved by inserting nulls to enforce strict hourly intervals. Second, inherent gaps are filled via a tiered strategy: short gaps (<12 h) use linear interpolation; medium gaps (12–24 h) use a diurnal-aware weighting scheme with relative weights of 0.6 for the local temporal context, 0.2 for each available value at and h, and 0.1 for each available value at and h; and long gaps (>24 h) utilize corresponding IFS data to maximize completeness while maintaining physical consistency. Consequently, atmospheric data becomes gap-free, while environmental data retains residual missing values.

(3) Spatiotemporal Matching of IFS Data to Station Data. Given the spatially irregular distribution of the station network contrasted with the high-resolution gridded nature of IFS data, we employ a nearest-neighbor approach to extract IFS data onto corresponding meteorological station coordinates, formalized in Eq. (2).

$$V_{s,t} = V_{g^*,t}, \quad \text{where} \quad g^* = \arg\min_{g \in G} \left( (\text{lat}_s - \text{lat}_g)^2 + (\text{lon}_s - \text{lon}_g)^2 \right), \tag{2}$$

where represents the variable value for station at time , denotes the set of all IFS grid points, and are the latitude and longitude coordinates. This approach preserves the original physical extremes and consistency of the high-resolution model output. An intermediate product matching IFS data to environmental stations is also generated to facilitate subsequent environmental estimation.

The resulting L2 dataset features standardized and temporally structured series, making it suitable for domain-adaptive pre-training, statistical analysis, event characterization, and sequence imputation tasks.

## 2.4 Environmental Data Imputation via Synergistic Estimation

In contrast to the relatively stable meteorological observations, environmental data exhibit higher incompleteness due to frequent station instability and transmission failures. To address long-duration invalid blocks that defy simple interpolation, we employ a synergistic approach for spatiotemporal estimation leveraging multiple covariates, enforcing a strict constraint of at least 1,000 valid observational records at each timestamp to guarantee robustness. This process generates the gap-free L2 extended dataset corresponding to Fig.1(d).

### 2.4.1 Element-Specific Strategies and Experimental Setup

To identify the better-performing estimation strategy for each environmental variable ($PM_{2.5}$, $PM_{10}$, $SO_2$, $NO_2$, $O_3$, CO, and AQI), we design and evaluate seven methods spanning different levels of complexity. The inputs to each method are observations from high-quality monitoring stations with valid target values at the corresponding timestamps. The outputs are estimated target values for station-time records with missing observations. The base covariates used by the LightGBM-based methods comprise static features, including station longitude, latitude, elevation, NDVI, and land-use type, together with temporal features and IFS-derived atmospheric variables. Notably, IFS products provide a common, physically consistent atmospheric background across heterogeneous station networks and locations with or without valid target observations. The seven methods differ in how they combine spatial distance information, geographic heterogeneity features, and nonlinear covariate learning, progressing from simple spatial baselines to complex stacking architectures. Methods (4), (5), and (7) further incorporate GWR-derived spatial coefficients as additional covariates to capture geographic non-stationarity. Based on the comparative results in Section 2.4.2, we assign the most appropriate method to each element, thereby forming element-specific estimation strategies. The specific methods evaluated are as follows:

(1) IDW: A classic geographic baseline that uses a weighted average based solely on spatial distance, without any covariates.

(2) LightGBM: A machine-learning model that learns nonlinear relationships between target values and the full set of base covariates.

(3) IDW+LightGBM Residual Correction: A hybrid method that first uses IDW to obtain baseline estimates and then trains a LightGBM model to learn and correct their residuals, thereby combining spatial-distance and covariate information.

(4) GWR+LightGBM: This method first employs GWR to derive location-specific regression coefficients that characterize how the relationships between selected variables and target values vary across space. These coefficients are then used as additional inputs to LightGBM, together with the base covariates, to produce final estimates.

(5) IDW+GWR+LightGBM Stacking: This method uses both IDW estimates and GWR-derived spatial coefficients as additional inputs to LightGBM, together with the base covariates, to produce final estimates.

(6) IDW+LightGBM Stacking: This method uses IDW estimates as additional inputs to LightGBM, together with the base covariates, to produce final estimates. Unlike Method (3), LightGBM directly predicts target values rather than residuals.

(7) IDW+GWR+LightGBM Residual Correction: This method extends Method (3) by incorporating GWR-derived spatial coefficients into the LightGBM residual model, thereby accounting for geographic non-stationarity during residual correction.

We use mean absolute error (MAE) and R-squared ($R^2$) as the primary metrics for evaluating overall estimation performance. MAE provides an intuitive measure of the average absolute difference between the estimated values and ground truth, with lower values indicating better performance. It is calculated as shown in Eq. (3).

$$\text{MAE} = \frac{1}{n}\sum_{i=1}^{n} |y_i - \hat{y}_i| \ , \tag{3}$$

where n is the number of samples,   is the ground truth of the i-th sample, and   is the corresponding estimated value.

$R^2$ quantifies the proportion of variance in the ground-truth values explained by the estimates, with higher values indicating better predictive performance. It is calculated as shown in Eq. (4).

$$R^2 = 1 - \frac{\sum_{i=1}^{n} (y_i - \hat{y}_i)^2}{\sum_{i=1}^{n} (y_i - \bar{y})^2}, \tag{4}$$

where   is the mean of all ground truth values.

To further assess systematic bias and upper-tail performance, we calculate mean bias (MB) and upper-tail mean absolute error ($MAE_{P90}$). MB measures the average signed difference between estimated and ground-truth values. It is calculated as shown in Eq. (5).

$$MB = \frac{1}{n} \sum_{i=1}^{n} (\hat{y}_i - y_i) , \tag{5}$$

Positive and negative MB values indicate systematic overestimation and underestimation, respectively, whereas values closer to zero indicate lower systematic bias.

For each environmental variable, the 90th percentile of the ground-truth values in the station-holdout test set is calculated. Let P90 denote this percentile, J90 denote the set of test samples whose ground-truth values are at or above P90, and n90 denote the number of samples in J90. $MAE_{P90}$ is then calculated according to Eq. (6).

$$MAE_{P90} = \frac{1}{n_{90}} \sum_{i \in \mathcal{I}_{90}} |y_i - \hat{y}_i|, \tag{6}$$

To evaluate the performance of the estimation methods at locations excluded from model training, 20% of the high-quality environmental monitoring stations were withheld to construct a spatial station-holdout test set before model fitting. This test set was used to assess estimation performance at monitoring stations not included in the training data.

### 2.4.2 Comparative Analysis and Mechanism Discussion

Table 2 summarizes the mean absolute error (MAE), while Table 3 reports the coefficient of determination ($R^2$) for the seven estimation methods across AQI, CO, $NO_2$, $O_3$, $PM_{10}$, $PM_{2.5}$, and $SO_2$. Mean bias (MB) and the 90th-percentile absolute error ($MAE_{p90}$) are provided in Supplementary Tables S3 and S4, respectively. These metrics characterize complementary aspects of estimation performance: MAE measures average absolute error, $R^2$ quantifies the proportion of observed variability explained by the estimates, MB evaluates systematic bias, and $MAE_{p90}$ characterizes the upper tail of the absolute error distribution. Together, they provide a comprehensive basis for assessing average accuracy, systematic deviations, and the control of relatively large errors.

Table 2: MAE of the seven estimation methods for each environmental element on the independent station-holdout test set. Values are rounded to four decimal places; boldface and underlining denote the best and second-best results, respectively.

| Method | AQI | CO | $NO_2$ | $O_3$ | $PM_{10}$ | $PM_{2.5}$ | $SO_2$ |
| --- | --- | --- | --- | --- | --- | --- | --- |
| GWR+LightGBM | 16.443 | 0.1796 | 8.1098 | 17.7632 | 20.0782 | 12.8781 | 2.8045 |
| IDW | 7.3734 | 0.1360 | 5.4242 | 8.4902 | 9.5007 | 6.0840 | 2.3289 |
| IDW+GWR+LightGBM Stacking | 7.4773 | 0.1312 | 5.3626 | 8.5405 | 9.7032 | 6.1250 | 2.2346 |
| IDW+LightGBM Residual | 7.4314 | 0.1376 | 5.4840 | 8.5514 | 9.6058 | 6.1203 | 2.3679 |
| IDW+LightGBM Stacking | 7.4587 | 0.1311 | 5.3754 | 8.5415 | 9.6802 | 6.1049 | 2.2316 |
| IDW+GWR+LightGBM Residual | 7.4515 | 0.1383 | 5.4840 | 8.5746 | 9.6468 | 6.1324 | 2.3836 |
| LightGBM | 16.4177 | 0.1808 | 8.1724 | 17.6874 | 20.0294 | 12.7970 | 2.8219 |

Table 3: $R^2$ of the seven estimation methods for each environmental element on the test set.

| Method | AQI | CO | $NO_2$ | $O_3$ | $PM_{10}$ | $PM_{2.5}$ | $SO_2$ |
| --- | --- | --- | --- | --- | --- | --- | --- |
| GWR+LightGBM | 0.4068 | 0.2265 | 0.5007 | 0.6803 | 0.342 | 0.3955 | 0.1154 |
| IDW | 0.8672 | 0.4049 | 0.7308 | 0.8854 | 0.8318 | 0.7904 | 0.2420 |
| IDW+GWR+LightGBM Stacking | 0.8564 | 0.4945 | 0.7456 | 0.8884 | 0.7559 | 0.7677 | 0.3245 |
| IDW+LightGBM Residual | 0.8671 | 0.4030 | 0.7309 | 0.8852 | 0.8315 | 0.7905 | 0.2385 |
| IDW+LightGBM Stacking | 0.8580 | 0.4947 | 0.7444 | 0.8884 | 0.7561 | 0.7708 | 0.3301 |
| IDW+GWR+LightGBM Residual | 0.8670 | 0.4021 | 0.7317 | 0.8852 | 0.8310 | 0.7904 | 0.2362 |
| LightGBM | 0.4097 | 0.2197 | 0.4921 | 0.6832 | 0.3441 | 0.4111 | 0.1108 |

Across the seven environmental variables, IDW provides the most consistent overall baseline. It achieves the lowest MAE for AQI, $O_3$, $PM_{10}$, and $PM_{2.5}$, with values of 7.3734, 8.4902, 9.5007, and 6.0840, respectively. It also yields the highest $R^2$ for AQI (0.8672) and $PM_{10}$ (0.8318). For $O_3$, IDW+GWR+LightGBM Stacking and IDW+LightGBM Stacking achieve an $R^2$ of 0.8884, slightly exceeding that of IDW (0.8854). For $PM_{2.5}$, IDW+LightGBM Residual produces the highest $R^2$ (0.7905), although the difference from IDW (0.7904) is negligible. In contrast, IDW+LightGBM Stacking achieves the lowest MAE and highest $R^2$ for both CO and $SO_2$, whereas IDW+GWR+LightGBM Stacking performs best for $NO_2$ in terms of these two metrics. The substantially higher MAE values obtained by LightGBM and GWR+LightGBM alone indicate that, under the current feature configuration and evaluation setting, these models do not achieve performance comparable to spatial interpolation. Because the concentration ranges and measurement scales differ among environmental variables, MAE comparisons are most appropriately interpreted within each variable rather than directly across variables.

The complementary metrics further demonstrate that improvements in average accuracy do not necessarily correspond to reductions in systematic bias or large errors. According to Supplementary Table S3, the smallest absolute MB is obtained by IDW+LightGBM Residual for AQI (0.0592), IDW for CO, $O_3$, and $SO_2$ (0.0022, 0.0569, and 0.0480, respectively), and IDW+GWR+LightGBM Residual for $PM_{10}$ and $PM_{2.5}$ (0.1751 and 0.1016). For $NO_2$, IDW has a slightly smaller absolute MB than IDW+GWR+LightGBM Residual (0.2101 versus 0.2154). More notably, IDW achieves the lowest $MAE_{p90}$ for all seven variables (Supplementary Table S4), indicating more effective control of errors in the upper tail of the absolute error distribution. Thus, although stacking methods improve average accuracy for selected variables, these gains do not consistently extend to relatively large estimation errors. This distinction highlights a trade-off between optimizing overall predictive accuracy and limiting large deviations, suggesting that method selection should account for the evaluation objectives of the intended application.

Across the seven environmental variables, IDW provides the most consistent overall baseline. It achieves the lowest MAE for AQI, $O_3$, $PM_{10}$, and $PM_{2.5}$, with values of 7.3734, 8.4902, 9.5007, and 6.0840, respectively. It also yields the highest $R^2$ for AQI (0.8672) and $PM_{10}$ (0.8318). For $O_3$, IDW+GWR+LightGBM Stacking and IDW+LightGBM Stacking achieve an $R^2$ of 0.8884, slightly exceeding that of IDW (0.8854). For $PM_{2.5}$, IDW+LightGBM Residual produces the highest $R^2$ (0.7905), although the difference from IDW (0.7904) is negligible. In contrast, IDW+LightGBM Stacking achieves the lowest MAE and highest $R^2$ for both CO and $SO_2$, whereas IDW+GWR+LightGBM Stacking performs best for $NO_2$ in terms of these two metrics. The substantially higher MAE values obtained by LightGBM and GWR+LightGBM alone indicate that, under the current feature configuration and evaluation setting, these models do not achieve performance comparable to spatial interpolation. Because the concentration ranges and measurement scales differ among environmental variables, MAE comparisons are most appropriately interpreted within each variable rather than directly across variables.

The complementary metrics further demonstrate that improvements in average accuracy do not necessarily correspond to reductions in systematic bias or large errors. According to Supplementary Table S3, the smallest absolute MB is obtained by IDW+LightGBM Residual for AQI (0.0592), IDW for CO, $O_3$, and $SO_2$ (0.0022, 0.0569, and 0.0480, respectively), and IDW+GWR+LightGBM Residual for $PM_{10}$ and $PM_{2.5}$ (0.1751 and 0.1016). For $NO_2$, IDW has a slightly smaller absolute MB than IDW+GWR+LightGBM Residual (0.2101 versus 0.2154). More notably, IDW achieves the lowest $MAE_{p90}$ for all seven variables (Supplementary Table S4), indicating more effective control of errors in the upper tail of the absolute error distribution. Thus, although stacking methods improve average accuracy for selected variables, these gains do not consistently extend to relatively large estimation errors. This distinction highlights a trade-off between optimizing overall predictive accuracy and limiting large deviations, suggesting that method selection should account for the evaluation objectives of the intended application.

The observed performance differences suggest complementary roles for spatial interpolation and machine-learning-based correction. IDW benefits from the spatial continuity of pollutant concentrations and information contributed by nearby monitoring stations, providing a robust baseline across different environmental variables. The limited and inconsistent improvements from residual learning suggest that the remaining errors after IDW interpolation are not uniformly predictable from the available auxiliary features. By comparison, stacking methods yield more apparent improvements for CO, $NO_2$, and $SO_2$ in terms of MAE and $R^2$, suggesting that combining spatial estimates with additional model predictions can capture information not fully represented by IDW alone. For $NO_2$, the improved performance of IDW+GWR+LightGBM

Stacking is consistent with a potential contribution from spatially varying relationships. Nevertheless, the consistently lower $MAE_{p90}$ obtained by IDW indicates that improvements in average performance do not necessarily make more complex methods preferable across all evaluation criteria.

Feature-importance results presented in Supplementary Section A.2 provide further insight into the predictive contributions of spatial and environmental variables. IDW estimates account for 88.45%, 89.19%, and 76.94% of feature importance in the CO, $NO_2$, and $SO_2$ stacking models, respectively. This dominance suggests that the stacking models rely primarily on the spatial estimates, while the machine-learning components provide supplementary adjustments. The importance of relative humidity and wind speed among the GWR-related variables for $NO_2$ further suggests that meteorological information may contribute to its estimation alongside spatially varying relationships. For AQI and $PM_{2.5}$, the importance of location, topography, NDVI, and land-use variables in the residual models suggests that environmental context may provide additional predictive information for characterizing discrepancies remaining after spatial interpolation. Collectively, these feature-importance patterns support the interpretation that spatial information provides the principal predictive signal, whereas auxiliary variables offer variable-specific refinements. However, feature importance reflects predictive contribution within the fitted models and should not be interpreted as direct evidence of physical causality.

Considering the four evaluation metrics together, IDW is selected as the preferred general-purpose method for AQI, $O_3$, $PM_{10}$, and $PM_{2.5}$, particularly given its consistently strong average accuracy and lower $MAE_{p90}$. For CO and $SO_2$, IDW+LightGBM Stacking is selected when improvements in MAE and $R^2$ are prioritized, whereas IDW remains advantageous for controlling relatively large errors. For $NO_2$, IDW+GWR+LightGBM Stacking provides the best

MAE and $R^2$, while IDW achieves a lower $MAE_{p90}$ and a slightly smaller absolute bias. Overall, IDW demonstrates the most consistent performance across the seven variables, while stacking methods provide targeted improvements for selected pollutants. The final method selection therefore reflects a balance among average estimation accuracy, systematic bias, and large-error control, rather than optimization of a single metric. These variable-specific strategies are subsequently used to generate the L2-Extended dataset. Further details on the gain-based feature importance of the LightGBM components and the associated predictive patterns are provided in Supplementary Section A.2.

### 2.4.3 Generation of L2 Extended Dataset

Based on the comparative evaluation in Section 2.4.2, CN-AEBench adopts an element-specific estimation strategy: IDW for $PM_{10}$ and $O_3$, IDW+LightGBM Residual Correction for $PM_{2.5}$ and AQI, IDW+GWR+LightGBM Stacking for $NO_2$, and IDW+LightGBM Stacking for CO and $SO_2$. These selected methods are applied to the remaining missing records in the aligned L2 environmental data to generate the gap-free L2 Extended dataset shown in Fig.1(d). Original observations are retained, and only missing records are replaced with estimated values. The resulting dataset provides continuous environmental records for applications such as health exposure assessment and the development of environmental imputation algorithms.

## 2.5 Multi-source Data Integration

The imputation strategy established in Sect. 2.4 resolves temporal discontinuities within the environmental monitoring records, yet a spatial mismatch between environmental and meteorological stations remains a fundamental barrier to constructing a unified dataset. To resolve this, we implement the final roadmap stage, Multi-source Data Integration (Fig.1(e)), by spatiotemporally matching environmental data to meteorological stations. Given the superior stability and consistency of the meteorological network, we designate its coordinates as standardized spatial anchors. Since meteorological stations do not natively monitor environmental variables, direct observation at these anchor points is unavailable. Rather than relying on naive geometric proximity, we directly extend the element-specific synergistic estimation strategy validated in Sect. 2.4, deploying the same optimal methods with the same covariate set to accurately estimate environmental variables at precise meteorological coordinates.

This process effectively fuses environmental records with atmospheric observations and IFS products to construct the unified L3 dataset. The L3 product provides spatially and temporally unified atmospheric-environmental records at meteorological station locations, enabling direct integration with AI weather and atmospheric chemistry models. Characterized by aligned coordinates, seamless temporal continuity, and documented estimation uncertainties, this dataset is tailored for advanced applications including data-driven AI forecasting and the investigation of coupled atmospheric-environmental processes.

# 3 Physical Consistency Evaluation of the L2 Dataset

To evaluate the physical consistency of CN-AEBench, this section focuses on the L2 dataset, which provides temporally continuous meteorological series while retaining environmental observations with residual missing values. L2 is selected because it preserves the quality-controlled observational basis and provides a common dataset for examining spatiotemporal patterns, cross-variable relationships, and the representation of typical atmospheric-environmental events. Evaluating L2 before environmental gap filling and cross-network spatial fusion helps characterize the physical consistency of the underlying data without conflating this assessment with the effects of subsequent imputation and fusion procedures. We conduct a macroscopic analysis of spatiotemporal distributions, regional correlation analysis, and case studies of high-impact events.

## 3.1 Overall Spatiotemporal Characteristics Evaluation

To validate the dataset's overall physical consistency, we conduct a macroscopic analysis of statistical properties and spatiotemporal patterns across the entire domain.

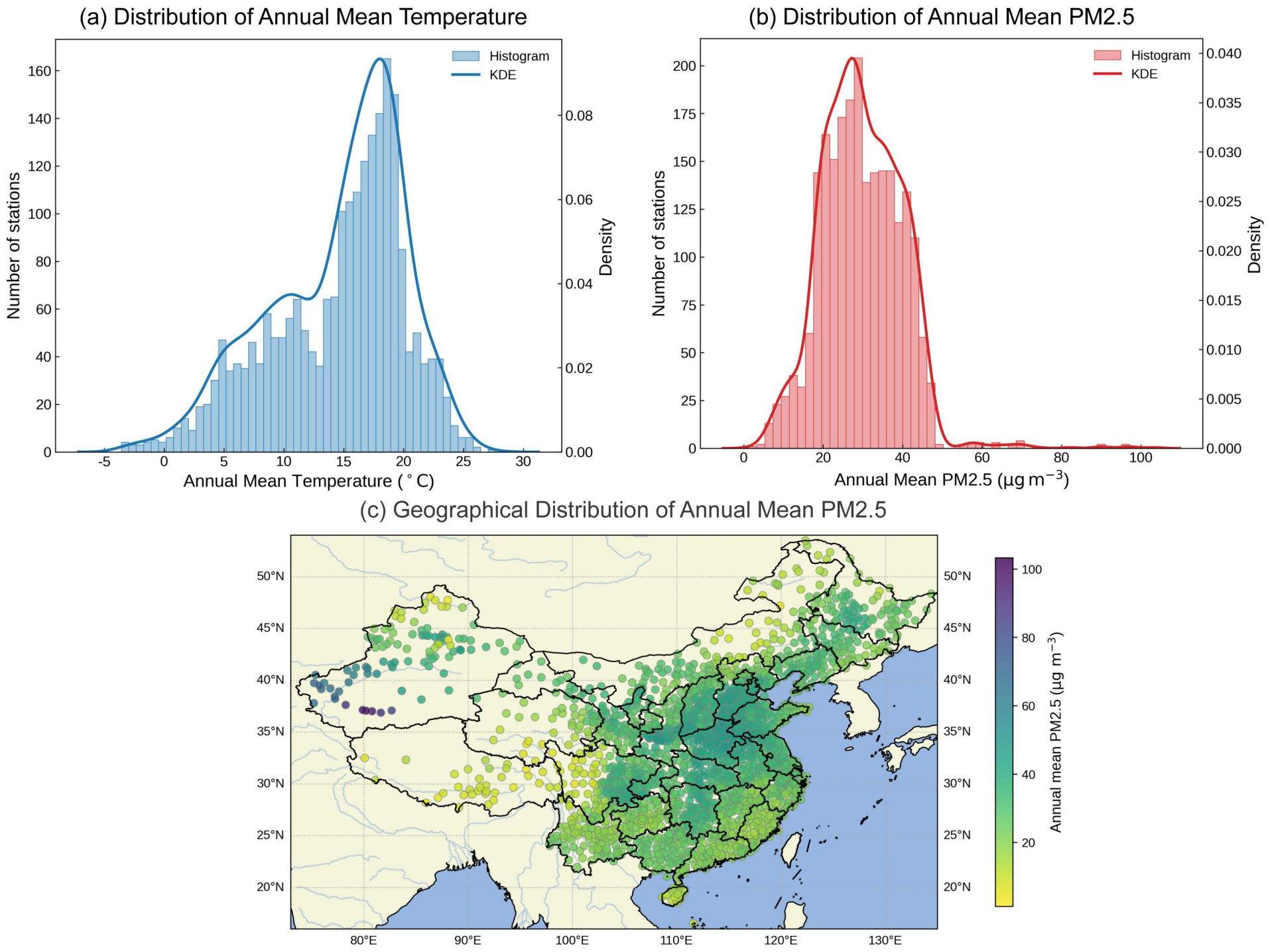

Figure 3: Statistics of CN-AEBench: (a) Histogram and Kernel Density Estimation (KDE) of annual mean Temperature. (b) Histogram and KDE of annual mean $PM_{2.5}$. (c) Spatial distribution map showing the heterogeneity of annual mean $PM_{2.5}$ concentrations.

Using temperature and $PM_{2.5}$ as representative indicators, we examine the dataset's distributional characteristics. As shown in Fig. 3(a-b), annual mean temperature distribution exhibits a positive skew, centered at approximately 18 °C, with a wide range of about 28 °C, indicating good coverage of diverse climate zones. The $PM_{2.5}$ concentration shows pronounced right-skewed distribution with a mode around 28 $\mu g\ m^{-3}$ and a tail extending beyond 80 $\mu g\ m^{-3}$.

Spatially (Fig.3(c)), $PM_{2.5}$ hotspots are highly concentrated in densely populated, industrialized central-eastern China, particularly the North China Plain, the Yangtze River Delta, and the Sichuan Basin, aligning with established literature (Ali et al., 2023; Jia et al., 2023; Zhang and Cheng, 2022). Conversely, southwestern and northeastern regions maintain superior air quality. Notably, elevated $PM_{2.5}$ around the Taklimakan Desert contributes to the distribution's long tail, driven primarily by natural dust sources and limited vegetation (Rupakheti et al., 2021).

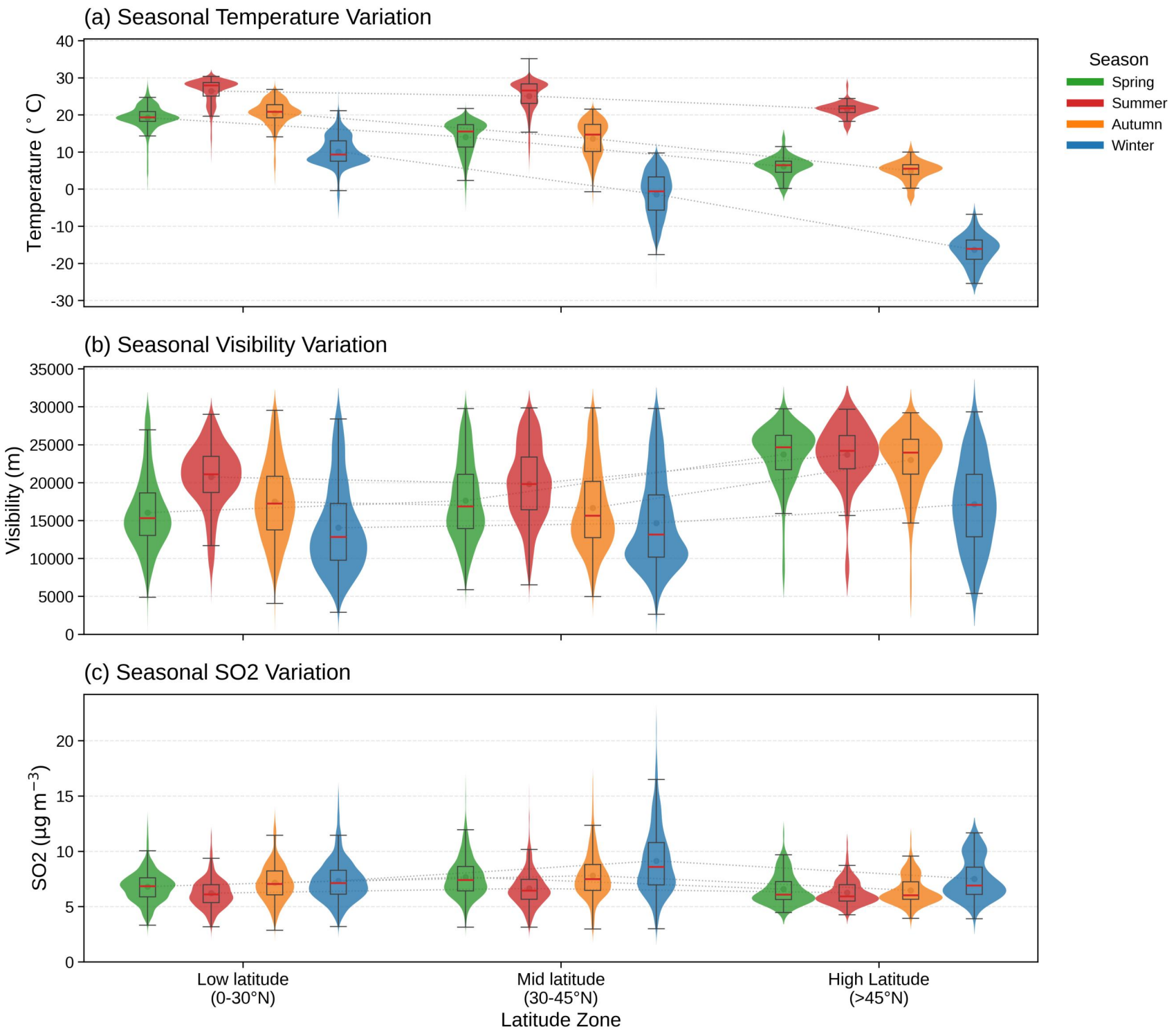

Figure 4: Comparative analysis of seasonal dynamics for (a) Temperature, (b) Visibility, and (c) $SO_2$ across three latitudinal zones in CN-AEBench. The violin plots illustrate the probability density distribution, while the internal boxplots and dashed lines highlight the statistical quartiles and latitudinal trends of seasonal means, respectively.

From a latitudinal and seasonal perspective (Fig.4), the dataset reveals distinct spatiotemporal patterns driven by physical and anthropogenic mechanisms.

First, temperature (Fig.4(a)) captures the dependence on solar radiation. Beyond the systematic decrease in annual means with latitude, seasonal amplitude exhibits striking latitudinal differentiation: low latitudes show minimal fluctuation, whereas high latitudes demonstrate drastic seasonal contrasts with significant winter drops, accurately reflecting Earth's zonal thermal characteristics.

Second, visibility (Fig.4(b)) exhibits complex seasonal dynamics driven by diverse mechanisms. A universal winter decline is observed across all zones, superimposed by a distinct latitudinal gradient. High-latitude regions maintain superior, stable visibility year-round (narrower distributional ranges). Conversely, low- and mid-latitudes show not only lower baselines but also substantial volatility — evidenced by elongated violin shapes — reflecting intensified spatiotemporal variability. This degradation aligns with aerosol optical extinction theory, attributable to the compound effects of intensive aerosol emissions, hygroscopic growth from higher humidity, and frequent stagnant conditions hindering dispersion.

Third, $SO_2$ (Fig.4(c)), a key precursor to secondary aerosols, exhibits a characteristic "winter-high, summer-low" seasonality, which is more pronounced in mid-to-high latitudes. This pattern aligns with the winter surge in heating-related coal combustion and unfavorable diffusion conditions, while lower summer concentrations are consistent with enhanced vertical mixing and wet deposition.

Collectively, these observations are consistent with findings from recent studies (Chen et al., 2024; Hao et al., 2024; Wang et al., 2018), confirming the physical consistency and reliability of the CN-AEBench dataset.

## 3.2 Representative Regional Evaluation

To further verify physical integrity at the local scale, we analyze correlations using Harbin as a representative station (Fig.5). The correlation matrix first confirms strong intra-domain consistency, such as the thermodynamic inverse relationship between temperature and pressure, and significant positive correlations among combustion-related pollutants (PM, $NO_2$, CO).

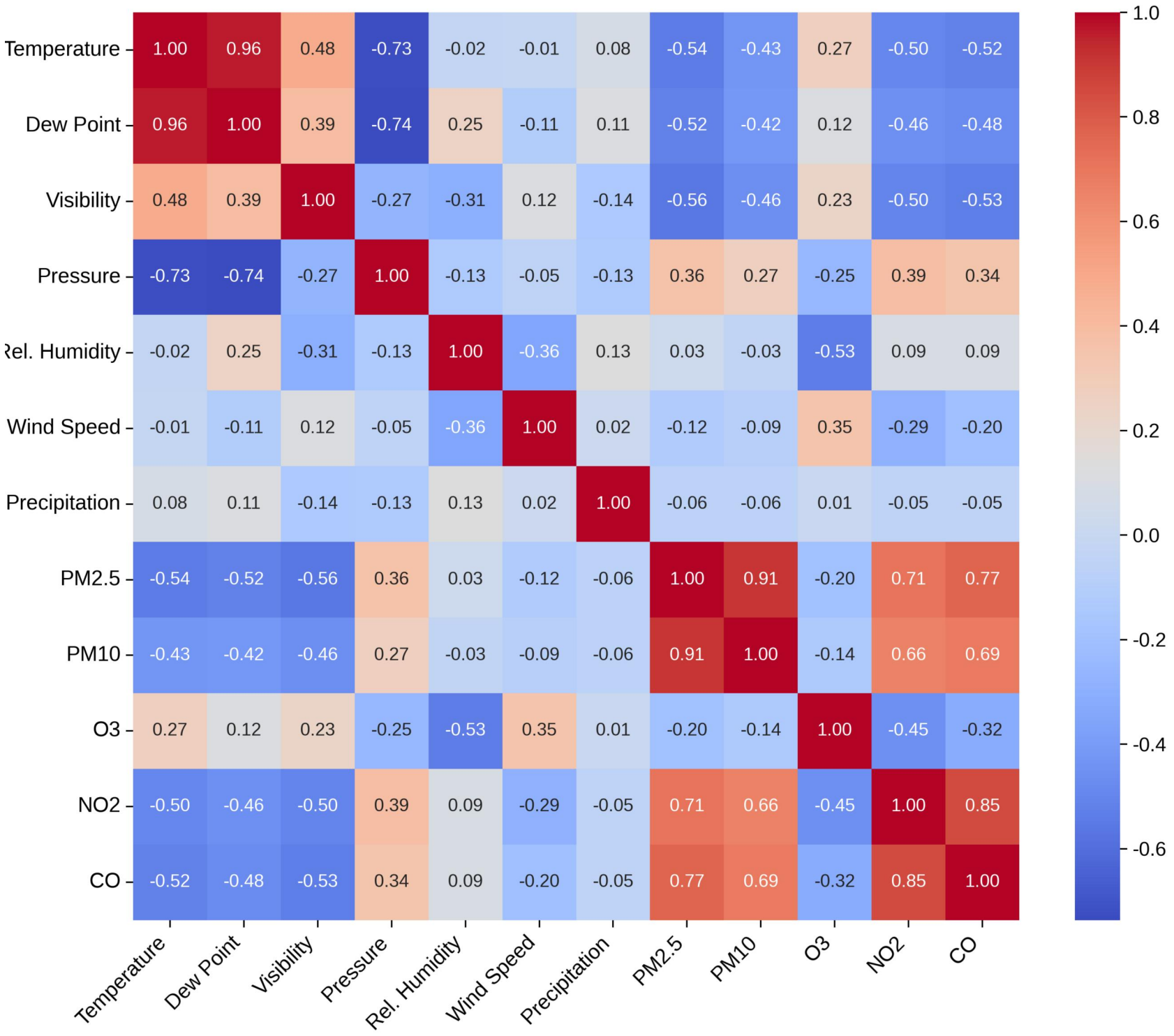

Figure 5: Feature correlation heatmap for the Harbin station in CN-AEBench. Red and blue squares denote positive and negative correlations, respectively.

The analysis further reveals cross-domain couplings consistent with physical mechanisms. Temperature exhibits clear negative correlations with major pollutants, aligning with accumulation patterns under cold, stable conditions (Li et al., 2020; Luo et al., 2021). Meanwhile, the negative $O_3$-$NO_2$ correlation follows established photochemical titration (Yao et al., 2025), while positive T-$O_3$ correlation reflects temperature-enhanced formation. Furthermore, wind speed shows expected negative correlations with all pollutants, validating the ventilation-dispersion mechanism (Meng et al., 2020). Visibility exhibits significant negative correlations with PM, conforming to aerosol optical extinction theory. Notably, the moderate wind speed coefficients suggest nonlinear dependencies or seasonal variations not fully captured by linear metrics.

In summary, these station-level findings validate that the fused data maintains high physical fidelity, effectively capturing complex regional couplings essential for a wide range of downstream applications and research.

## 3.3 Case Analysis of Typical Events

To validate the efficacy of CN-AEBench in capturing extreme atmospheric-environmental events, we select three representative case studies spanning distinct meteorological phenomena: a severe North China haze–fog episode (December 26–31, 2023), a typhoon-rainstorm event (Huizhou, July 2025), and a sandstorm event (Hotan, May 2025), all corroborated by corresponding official meteorological alerts. This section presents a detailed analysis of the haze–fog episode, corroborated by official "Severe Haze Warnings" and "Red Heavy Fog Alerts"; the remaining two cases are documented with full visualizations in the official repository.

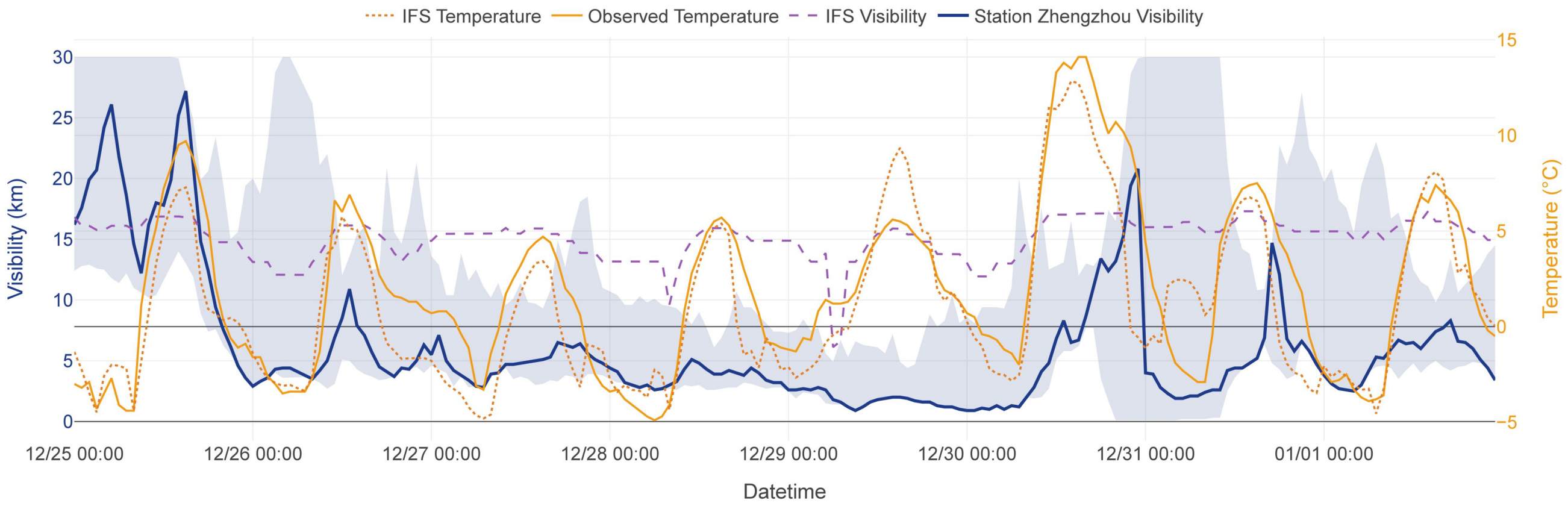

Figure 6: Case analysis of the North China haze–fog episode: Temperature and Visibility evolution from CN-AEBench multi-station observations compared with IFS product.

As shown in Fig. 6, in-situ visibility at Zhengzhou station (blue line) and the inter-station ensemble range (light blue shading) plummets to critically low levels. Notably, while the IFS product reasonably captures temperature trends, it exhibits significant deviations in visibility simulation, failing to accurately predict the intensity and duration of this extreme low-visibility event. This discrepancy underscores the irreplaceable value of high-quality in-situ observations for model validation and improvement.

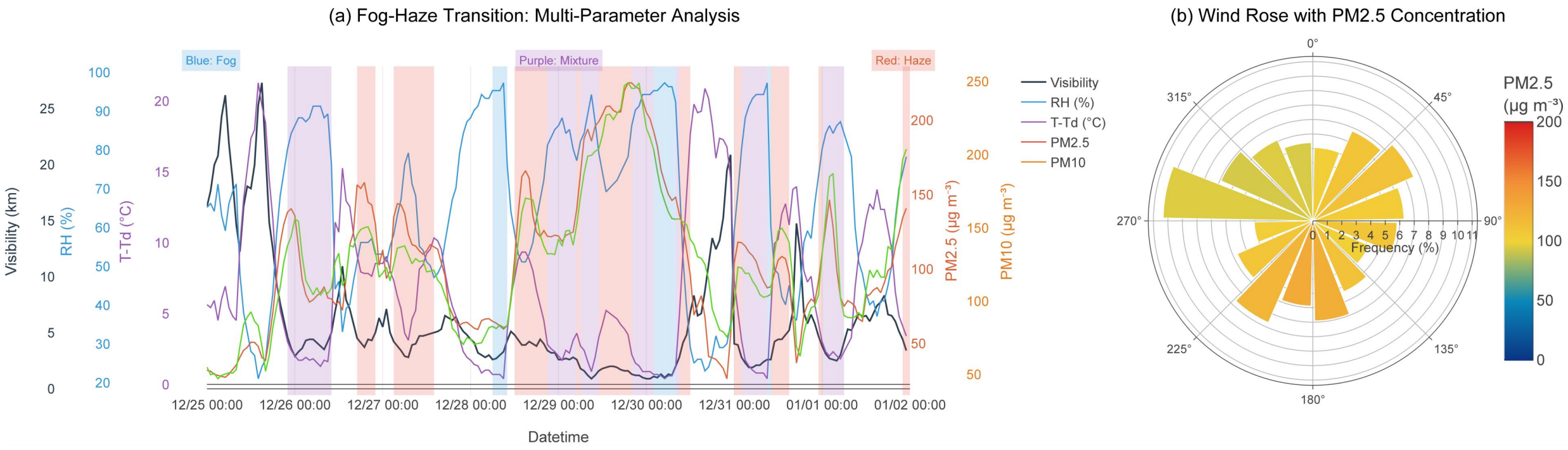

Figure 7: Case analysis of the North China haze–fog episode: (a) Phase-resolved analysis of fog, haze, and mixed states with multiple parameters. (b) Wind-rose diagram showing $PM_{2.5}$ concentration dependence on wind direction.

Fig.7(a) reveals the event's multi-stage evolution. During the "fog" phase, relative humidity remains elevated with visibility severely reduced by moisture-driven extinction, while PM concentrations remain relatively low. The subsequent "haze" phase sees surging PM concentrations, with visibility continuing to deteriorate despite declining relative humidity, reflecting aerosols as the dominant factor in visibility degradation. The transitional "fog-haze mixture" phase captures complex hygroscopic growth, likely involving aerosols deliquescence and efflorescence cycles. Additionally, Fig.7(b) shows that northwesterly winds predominate during the study period, whereas elevated $PM_{2.5}$ concentrations are more frequently associated with southerly winds, suggesting that southerly flow conditions are more favorable for pollution buildup. This comprehensive characterization of distinct fog, haze, and mixed phases, along with their atmospheric drivers, demonstrates CN-AEBench's capability to effectively capture complex atmospheric-environmental coupling.

Similar conclusions are drawn from the typhoon-rainstorm and sandstorm cases. Interactive visualizations for both cases are available in the repository.

# 4 Application of CN-AEBench to WRF-Chem Data Assimilation

To assess the utility of CN-AEBench for regional atmospheric chemistry modeling, ground-based environmental observations from its L2 data layer were incorporated into WRF-Chem. Considering the important role of particulate matter in atmospheric visibility, this application focused on evaluating the effects of observational constraints on the simulation of near-surface $PM_{2.5}$ and $PM_{10}$ concentrations.

## 4.1. WRF-Chem Configuration and Experimental Design

WRF-Chem version 4.3 was used to conduct numerical simulations over the eastern Yangtze River Delta. The model employed two nested domains with horizontal grid spacings of 3 and 1 km for the outer and inner domains, respectively. The corresponding horizontal grid dimensions were $112 \times 85$ and $96 \times 93$. The vertical domain comprised 40 levels, with a model top pressure of 50 hPa. Gas-phase chemistry was represented by the Carbon Bond Mechanism Z (CBMZ), coupled with the MOSAIC aerosol module using four aerosol size bins. Anthropogenic emissions were obtained from the MEIC 2019 emission inventory.

The simulation period extended from 20:00 on January 1 to 20:00 on January 19, 2025 (Beijing Time, BJT). Two experiments were conducted to examine the effects of ground-based observations on model performance: a non-data-assimilation experiment (NoDA) and a data-assimilation experiment (DA). Both experiments used identical model configurations, emission inputs, and simulation periods. In the DA experiment, quality-controlled ground-based environmental observations from CN-AEBench were incorporated to constrain the model fields, with assimilation updates performed at predefined time intervals.

The evaluation focused on near-surface $PM_{2.5}$ and $PM_{10}$ concentrations. Hourly concentration variations and statistical performance metrics were evaluated by comparing model outputs with matched ground-based observations.

## 4.2. Hourly Variations in Particulate Matter Concentrations

To investigate the influence of data assimilation on particulate matter simulations, hourly statistics were calculated for $PM_{2.5}$ and $PM_{10}$ observations and the corresponding model simulations at the monitoring stations throughout the study period. The resulting regional mean concentration time series are presented in Fig.8, showing the variations in the NoDA, DA, and observational datasets over the entire simulation period. The black, orange, and blue curves represent ground-based observations, simulations without data assimilation, and simulations with data assimilation, respectively.

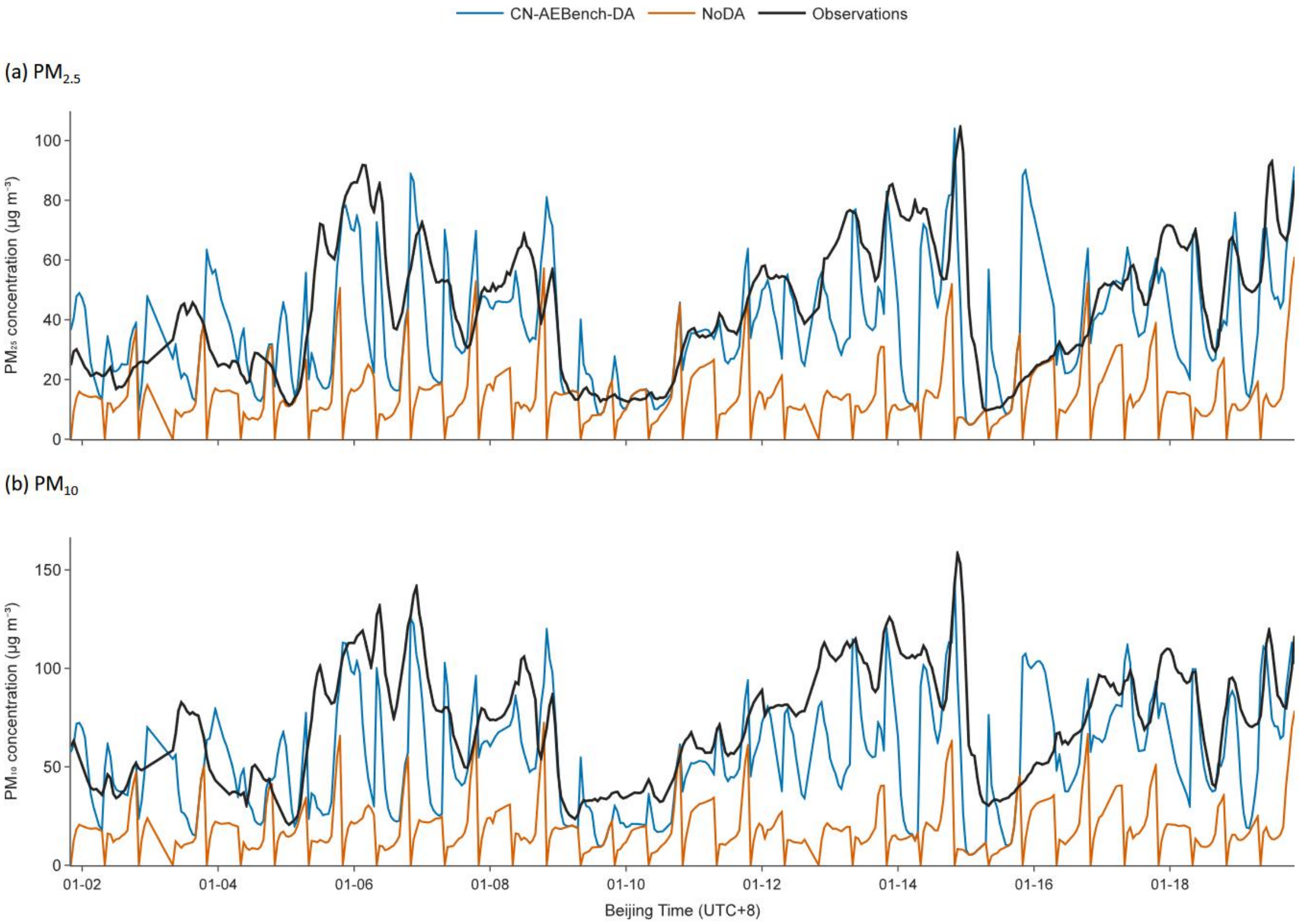

Figure 8. Comparison of hourly simulated and observed particulate matter concentrations during the evaluation period: (a) $PM_{2.5}$ and (b) $PM_{10}$. The three curves represent the CN-AEBench data assimilation experiment (DA), the non-data-assimilation experiment (NoDA), and ground-based observations, respectively.

The hourly $PM_{2.5}$ variations indicate that the NoDA experiment exhibited certain discrepancies in reproducing the observed concentration variations. In particular, the simulated results failed to adequately capture concentration peaks during periods of elevated observed concentrations. After incorporating ground-based observations, the DA experiment produced a concentration time series that was generally closer to the observations, with a more pronounced response to high-concentration episodes. Over the entire simulation period, the maximum regional mean concentrations of $PM_{2.5}$ were 104.32, 103.61, and 61.08 $\mu g\ m^{-3}$ for the observations, DA, and NoDA experiments, respectively. Compared with the NoDA experiment, the DA simulations more accurately reproduced the observed high-concentration variations, demonstrating a clear improvement in the representation of concentration peaks.

Similar features were observed in the hourly $PM_{10}$ variations. The NoDA experiment showed a relatively pronounced underestimation of observed concentration peaks, whereas the DA experiment exhibited better agreement with observations across multiple concentration variation stages. The maximum regional mean $PM_{10}$ concentrations were 158.25, 144.62, and 78.52 $\mu gm^{-3}$ for the observations, DA, and NoDA experiments, respectively. Compared with $PM_{2.5}$, $PM_{10}$ exhibited larger concentration variations. Nevertheless, data assimilation also improved the representation of $PM_{10}$ concentration variations, particularly by reducing the underestimation during high-concentration periods.

Overall, the hourly variations of both $PM_{2.5}$ and $PM_{10}$ demonstrate that the DA experiment performed better than the NoDA experiment. Data assimilation not only improved the agreement between simulated concentrations and ground-based observations but also enhanced the model's ability to reproduce high-concentration episodes and their associated peak characteristics.

## 4.3. Quantitative Evaluation of Particulate Matter Simulations

The effects of data assimilation were further quantified using $PM_{2.5}$ and $PM_{10}$ observations from 31 environmental monitoring stations. The NoDA and DA simulations were evaluated through station-level, time-matched comparisons. Following quality control and temporal matching, 12,056 valid station-time pairs were obtained for $PM_{2.5}$ and 12,048 for $PM_{10}$.

Model performance was assessed using the root mean square error (RMSE), mean absolute error (MAE), mean bias (MB), and Pearson correlation coefficient (R). The MAE and MB were calculated according to Eqs. (3) and (5), respectively. The RMSE and R were calculated as follows:

$$\text{RMSE} = \sqrt{\frac{1}{N}\sum_{i=1}^{N}(P_i - O_i)^2} \tag{7}$$

$$R = \frac{\sum_{i=1}^{N}(P_i-\bar{P})(O_i-\bar{O})}{\sqrt{\sum_{i=1}^{N}(P_i-\bar{P})^2\sum_{i=1}^{N}(O_i-\bar{O})^2}} \tag{8}$$

where Pi and Oi denote the model-simulated and observed values of the ith sample, respectively; $\bar{P}$ and $\bar{O}$ represent the corresponding sample means; and N is the number of valid matched samples.

As shown in Tables 4 and 5, the CN-AEBench-assisted data assimilation experiment (CN-AEBench-DA) substantially improved the hourly simulations of both $PM_{2.5}$ and $PM_{10}$ compared with the NoDA experiment. For $PM_{2.5}$, the RMSE decreased from 38.914 to 25.480 $\mu gm^{-3}$, corresponding to a reduction of 34.52%, while the MAE decreased from 30.988 to 19.020 $\mu gm^{-3}$, representing a reduction of 38.62%. Similarly, for $PM_{10}$, the RMSE and MAE decreased from 62.742 to 37.129 $\mu g\ m^{-3}$ and from 53.223 to 28.656 $\mu g\ m^{-3}$, respectively, corresponding to reductions of 40.82% and 46.16%.

Table 4. Performance of NoDA and CN-AEBench-assisted data assimilation experiments for hourly $PM_{2.5}$ and $PM_{10}$ simulations.

| Variable | Experiment | N | RMSE | MAE | MB | R |
| --- | --- | --- | --- | --- | --- | --- |
| $PM_{2.5}$ | NoDA | 12,056 | 38.914 | 30.988 | −29.070 | 0.058 |
| | CN-AEBench-DA | 12,056 | 25.480 | 19.020 | −6.082 | 0.413 |
| $PM_{10}$ | NoDA | 12,048 | 62.742 | 53.223 | −52.633 | 0.117 |
| | CN-AEBench-DA | 12,048 | 37.129 | 28.656 | −16.549 | 0.453 |

Table 5. Relative error reductions compared with NoDA and evaluation coverage.

| Variable | RMSE Reduction (%) | MAE Reduction (%) | Common Stations | Valid Hours |
| --- | --- | --- | --- | --- |
| $PM_{2.5}$ | 34.52 | 38.62 | 31 | 421 |
| $PM_{10}$ | 40.82 | 46.16 | 31 | 421 |

The mean bias (MB) further indicates that data assimilation alleviated the systematic underestimation of particulate matter concentrations. In the NoDA experiment, the MB values were $-29.070$ $\mu g\ m^{-3}$ for $PM_{2.5}$ and $-52.633$ $\mu gm^{-3}$ for $PM_{10}$. Following data assimilation, these values shifted to $-6.082$ and $-16.549$ $\mu gm^{-3}$, respectively, indicating substantially reduced negative biases.

In addition, the Pearson correlation coefficients (R) increased from 0.058 to 0.413 for $PM_{2.5}$ and from 0.117 to 0.453 for $PM_{10}$. This improvement suggests enhanced consistency between simulated and observed concentration variations. Overall, the reductions in RMSE, MAE, and absolute MB, together with the increases in R, demonstrate the improved performance of WRF-Chem simulations when constrained by CN-AEBench L2 observations. These quantitative findings are consistent with the patterns observed in the hourly concentration time series.

## 4.4. Station-Level Diagnostics at Assimilated Monitoring Sites

To further characterize the effects of data assimilation across individual monitoring sites, station-level evaluations were conducted for $PM_{2.5}$ and $PM_{10}$ at the 31 stations included in the assimilation experiment. The station-specific performance metrics are provided in Tables S5 and S6.

For $PM_{2.5}$, the MAE decreased at all 31 stations following data assimilation, with relative reductions ranging from 23.1% to 45.4% and a median reduction of 38.9%. The station-level Pearson correlation coefficients also increased, from $-0.074$–0.200 in the NoDA experiment to 0.316–0.548 in the DA experiment.Similar improvements were observed for $PM_{10}$. The MAE decreased at all 31 stations, with reductions ranging from 29.6% to 52.9% and a median reduction of 45.5%. The Pearson correlation coefficients increased from −0.008–0.205 in the NoDA experiment to 0.343–0.530 in the DA experiment.

Overall, the station-level diagnostics indicate consistent reductions in particulate matter concentration errors and improved temporal agreement between simulated and observed concentrations at the assimilated monitoring sites.

# 5 Discussion and Conclusion

The integration of atmospheric and environmental observations remains challenging because meteorological and air-quality monitoring networks differ in spatial coverage and temporal completeness. Although atmospheric reanalysis provides continuous meteorological fields, it cannot fully replace ground-based observations of local near-surface conditions and pollution extremes. These challenges motivate a unified dataset that integrates station observations with atmospheric covariates while distinguishing direct observations from imputed and spatially estimated values.

We present CN-AEBench, an hourly atmospheric-environmental dataset for China integrating 2,267 meteorological stations, 2,579 environmental monitoring stations, and ECMWF Integrated Forecasting System (IFS) data. Coverage begins in September 2023, with daily rolling updates and an approximate publication latency of 1–2 days. The dataset contains 49 variables: 8 static descriptive variables, 15 atmospheric observation variables, 19 IFS-derived variables, and 7 environmental variables ($PM_{2.5}$, $PM_{10}$, $SO_2$, $NO_2$, $O_3$, CO, and AQI). This structure provides a common temporal framework for analyzing meteorological conditions and air-quality variability.

CN-AEBench combines quality-controlled station observations, station-matched IFS covariates, spatial interpolation, and machine-learning-based estimation. Seven candidate methods based on inverse-distance weighting (IDW), LightGBM, geographically weighted regression (GWR), residual correction, and stacking were evaluated. The selected methods vary by pollutant: IDW for $O_3$ and $PM_{10}$; IDW with LightGBM residual correction for $PM_{2.5}$ and AQI; IDW–GWR–LightGBM stacking for $NO_2$; and IDW–LightGBM stacking for CO and $SO_2$. This pollutant-specific strategy reflects differences in estimation performance and avoids assuming that a single, more complex model is optimal for all variables.

The dataset comprises four processing layers. L1 contains quality-controlled direct observations. L2 aligns meteorological observations with IFS covariates while retaining missing environmental observations. L2-Extended fills missing environmental records at the original environmental monitoring stations. L3 estimates the seven environmental variables at the 2,267 meteorological station locations. The resulting L3 product contains 52,938,984 records and 45 columns. By distinguishing observations, temporal imputation, and spatial estimation, these layers allow users to select products according to their analytical needs.

We assess CN-AEBench through physical-consistency analyses, station-level spatial hold-out validation, and regional performance comparisons. The physical-consistency analyses show recognizable spatial and seasonal patterns, pollutant–meteorology relationships, and temporal evolution during representative haze–fog, typhoon–rainstorm, and sandstorm events. The spatial hold-out experiment evaluates 2,588,215 station-hour records from 493 withheld stations. The selected methods achieve $R^2$ values of approximately 0.83–0.89 for $O_3$, $PM_{10}$, and AQI, 0.50–0.79 for $NO_2$, $PM_{2.5}$, and CO, and 0.33 for $SO_2$. Residual correction reduces absolute mean bias for AQI and $PM_{2.5}$ at a modest increase in MAE relative to IDW, whereas IDW achieves the lowest MAE_P90 for all seven environmental variables. These results highlight trade-offs between average accuracy, systematic bias, and errors at relatively high concentrations.

Estimation performance also varies geographically and across land-use categories. The Yangtze River Delta and Pearl River Delta generally show lower errors than the Chengdu–Chongqing region and several north-western areas. Some subgroup results require caution: for example, the $PM_{10}$ $R^2$ of 0.32 for the Gobi category is based on a single station, while $PM_{10}$ shows a negative mean bias in Gansu (MB = -1.44). These findings indicate that overall metrics alone are insufficient to characterize the reliability of estimates across different regions.

Several limitations remain. First, coverage begins in September 2023, restricting long-term trend analysis and historical event reconstruction. Second, monitoring stations are unevenly distributed, and estimation accuracy varies across regions and pollutants, particularly for $SO_2$. Third, the spatial hold-out experiment does not establish temporal generalization to unseen periods or independently validate the temporal imputation used in L2-Extended. Consequently, dataset completeness should not be interpreted as uniform accuracy across all values. Future work could extend historical coverage and evaluate the contribution of satellite-derived aerosol products, emission inventories, and other environmental information, with their benefits tested empirically.

In conclusion, CN-AEBench provides an hourly, multi-source atmospheric-environmental dataset for China, supported by a documented processing workflow, pollutant-specific estimation methods, and four complementary data layers. Its main contributions are the integration of heterogeneous monitoring networks with IFS information, the explicit distinction between observations and estimated products, and evaluation of physical consistency, spatial hold-out accuracy, and regional variability. By documenting both its capabilities and limitations, CN-AEBench provides a reusable resource for atmospheric-environmental research and a foundation for further improvements in data integration and estimation.

## ASSOCIATED CONTENT

### Supporting Information

The Supporting Information is available free of charge.

Detailed descriptions of the CN-AEBench dataset, including supplementary tables of variables and data products, additional data-processing details, and supplementary figures.

## AUTHOR INFORMATION

### Funding Sources

This study was supported in part by the Original Exploration Project of the National Natural Science Foundation of China under Grant 42450163, in part by the Meteorological Joint Funds of the National Natural Science Foundation of China under Grant U2542211、U2542212, and in part by the National Natural Science Foundation of China under Grant 42635009、42405147.

### Notes

The CN-AEBench dataset is archived in Science Data Bank (ScienceDB) under DOI: https://doi.org/10.57760/sciencedb.31856. The project repository, which contains archived data and daily updates, is available at https://github.com/AIWeather126/CN-AEBench-Access. During peer review, the dataset is accessible through the reviewer-only link: https://www.scidb.cn/s/v6JBvi.

The dataset was constructed using data from multiple sources. Atmospheric observations were obtained from the China Meteorological Data Service Centre (https://data.cma.cn/). Environmental observations were obtained from the China National Environmental Monitoring Centre (https://www.cnemc.cn/sssj/) and provincial monitoring platforms, including Shanghai (https://sthj.sh.gov.cn/) and Jiangsu (https://sthjt.jiangsu.gov.cn/). Land-use and land-cover data (CNLUCC) were obtained from the Resource and Environment Science and Data Center (https://www.resdc.cn/). NDVI data were obtained from NASA MODIS via NASA Earthdata Search (https://search.earthdata.nasa.gov/). Station elevation information, in part, and administrative boundary information were derived from Google Maps Platform (https://www.google.com/maps) and Aliyun DataV Atlas (http://datav.aliyun.com/tools/atlas/), respectively. ECMWF IFS data were obtained from the European Centre for Medium-Range Weather Forecasts (https://www.ecmwf.int/). Access windows and historical data availability vary among the original data providers.

## ACKNOWLEDGMENT

The authors acknowledge the organizations and agencies that provide the meteorological, environmental, land-use, vegetation, and atmospheric model data used in this study.

## ABBREVIATIONS

AQI, air quality index; CNLUCC, China Land Use/Cover Dataset; ECMWF, European Centre for Medium-Range Weather Forecasts; GWR, geographically weighted regression; IFS, Integrated Forecasting System; IDW, inverse-distance weighting; MAE, mean absolute error; MODIS, Moderate Resolution Imaging Spectroradiometer; NDVI, normalized difference vegetation index; $PM_{2.5}$, particulate matter with an aerodynamic diameter of 2.5 μm or less;

$PM_{10}$, particulate matter with an aerodynamic diameter of 10 μm or less; $R^2$, coefficient of determination.

# REFERENCES

Achite, M., O. M. Katipoğlu, M. Javari, and T. Caloiero, 2024: Hybrid interpolation approach for estimating the spatial variation of annual precipitation in the Macta basin, Algeria. Theoretical and Applied Climatology, 155(2), 1139–1166. doi: 10.1007/s00704-023-04685-w.

Ali, M. A., Z. W. Huang, M. Bilal, M. E. Assiri, A. Mhawish, J. E. Nichol, G. de Leeuw, M. Almazroui, Y. Wang, and Y. Alsubhi, 2023: Long-term $PM_{2.5}$ pollution over China: Identification of $PM_{2.5}$ pollution hotspots and source contributions. Science of The Total Environment, 893, 164871. doi: 10.1016/j.scitotenv.2023.164871.

Alotaibi, E., and N. Nassif, 2024: Artificial intelligence in environmental monitoring: in-depth analysis. Discover Artificial Intelligence, 4(1), 84. doi: 10.1007/s44163-024-00198-1.

Ascenso, G., A. Ficchì, M. Giuliani, E. Scoccimarro, and A. Castelletti, 2024: Downscaling, bias correction, and spatial adjustment of extreme tropical cyclone rainfall in ERA5 using deep learning. Weather and Climate Extremes, 46, 100724. doi: 10.1016/j.wace.2024.100724.

Assiri, M. E., and S. Qureshi, 2022: A Multi-Source Data Fusion Method to Improve the Accuracy of Precipitation Products: A Machine Learning Algorithm. Remote Sensing, 14(24), 6389. doi: 10.3390/rs14246389.

Baklanov, A., and Y. Zhang, 2020: Advances in air quality modeling and forecasting. Global Transitions, 2, 261–270. doi: 10.1016/j.glt.2020.11.001.

Betancourt, C., T. Stomberg, R. Roscher, M. G. Schultz, and S. Stadtler, 2021: AQ-bench: A benchmark dataset for machine learning on global air quality metrics. Earth Syst. Sci. Data, 13(6), 3013–3033. doi: 10.5194/essd-13-3013-2021.

Brunsdon, C., A. S. Fotheringham, and M. E. Charlton, 1996: Geographically Weighted Regression: A Method for Exploring Spatial Nonstationarity. Geographical Analysis, 28(4), 281–298. doi: 10.1111/j.1538-4632.1996.tb00936.x.

Chadalavada, S., O. Faust, M. Salvi, S. Seoni, N. Raj, U. Raghavendra, A. Gudigar, P. D. Barua, F. Molinari, and R. Acharya, 2025: Application of artificial intelligence in air pollution monitoring and forecasting: A systematic review. Environmental Modelling & Software, 185, 106312. doi: 10.1016/j.envsoft.2024.106312.

Chao, L. J., K. Zhang, Z.-L. Yang, J. F. Wang, P. R. Lin, J. J. Liang, Z. J. Li, and Z. Gu, 2021: Improving flood simulation capability of the WRF-Hydro-RAPID model using a multi-source precipitation merging method. Journal of Hydrology, 592, 125814. doi: 10.1016/j.jhydrol.2020.125814.

Chen, L., F. Zhang, J. Y. Ren, Z. G. Li, W. Q. Xu, Y. L. Sun, L. L. Liu, and X. M. Wang, 2024: Changes in wintertime visibility across China over 2013–2019 and the drivers: A comprehensive assessment using machine learning method. Science of The Total Environment, 912, 169516. doi: 10.1016/j.scitotenv.2023.169516.

Chen, S. Q., Y. Zhang, J. J. Xu, W. Q. Shen, G. L. Ye, and Z. B. Lu, 2022: Data assimilation of adaptive observation and application for typhoon forecasts over the Western North Pacific. Atmospheric Research, 276, 106274. doi: 10.1016/j.atmosres.2022.106274.

Ester, M., H.-P. Kriegel, J. Sander, and X. W. Xu, 1996: A density-based algorithm for discovering clusters in large spatial databases with noise. Proceedings of the Second International Conference on Knowledge Discovery and Data Mining, Portland, Oregon, AAAI Press, 226–231.

Fioletov, V. E., C. A. McLinden, D. Griffin, I. Abboud, N. Krotkov, P. J. T. Leonard, C. Li, J. Joiner, N. Theys, and S. Carn, 2023: Version 2 of the global catalogue of large anthropogenic and volcanic $SO_2$ sources and emissions derived from satellite measurements. Earth Syst. Sci. Data, 15, 75–93. doi: 10.5194/essd-15-75-2023.

Gao, L., L. H. Ren, Z. Q. Liu, W. Sun, J. L. Jin, W. You, J. S. Jing, and P. Yan, 2025: Improving $PM_{2.5}$ forecasts with three-dimensional variation data assimilation of visibility observations in China. Atmospheric Environment, 356, 121296. doi: 10.1016/j.atmosenv.2025.121296.

Glawion, L., J. Polz, H. Kunstmann, B. Fersch, and C. Chwala, 2025: Global spatio-temporal ERA5 precipitation downscaling to km and sub-hourly scale using generative AI. npj Climate and Atmospheric Science, 8(1), 219. doi: 10.1038/s41612-025-01103-y.

Golyak, I., V. Glushkov, R. Gylka, I. Vintaykin, A. Morozov, and I. Fufurin, 2026: Quantitative remote sensing of sulfur dioxide emissions from industrial plants using passive Fourier transform infrared (FTIR) spectroscopy. Environments, 13, 61, doi: 10.3390/environments13010061.

Gupta, P., R. C. Levy, S. Mattoo, L. A. Remer, and L. A. Munchak, 2016: A surface reflectance scheme for retrieving aerosol optical depth over urban surfaces in MODIS Dark Target retrieval algorithm. Atmos. Meas. Tech., 9(7), 3293–3308. doi: 10.5194/amt-9-3293-2016.

Han, T., S. Guo, Z. H. Chen, W. H. Xu, and L. Bai, 2024: How far are today's time-series models from real-world weather forecasting applications?. arXiv e-prints, arXiv:2406.14399, doi: 10.48550/arXiv.2406.14399.

Hao, H. F., K. C. Wang, C. F. Zhao, G. C. Wu, and J. Li, 2024: Visibility-derived aerosol optical depth over global land from 1959 to 2021. Earth Syst. Sci. Data, 16(7), 3233–3260. doi: 10.5194/essd-16-3233-2024.

He, C. Y., J. X. Zhang, Z. F. Liu, and Q. X. Huang, 2022: Characteristics and progress of land use/cover change research during 1990–2018. Journal of Geographical Sciences, 32(3), 537–559. doi: 10.1007/s11442-022-1960-2.

Hersbach, H., and Coauthors, 2020: The ERA5 global reanalysis. Quarterly Journal of the Royal Meteorological Society, 146(730), 1999–2049. doi: 10.1002/qj.3803.

Huang, L. D., Y. Zhang, D. H. Wang, and Z. L. Zeng, 2024: Quantifying the impact of assimilating sensitive observations on heavy precipitation forecast with ensemble-based forecast sensitivity to observations technique. Atmospheric Research, 298, 107144. doi: 10.1016/j.atmosres.2023.107144.

Jia, H. J., S. Y. Zang, L. J. Zhang, E. Yakovleva, H. J. Sun, and L. Sun, 2023: Spatiotemporal characteristics and socioeconomic factors of $PM_{2.5}$ heterogeneity in mainland China during the COVID-19 epidemic. Chemosphere, 331, 138785. doi: 10.1016/j.chemosphere.2023.138785.

Jiang, R. H., Z. N. Wang, J. W. Yong, P. Jeph, Q. J. Chen, Y. Kobayashi, X. Song, S. Fukushima, and T. Suzumura, 2023: Spatio-temporal meta-graph learning for traffic forecasting.

Proceedings of the Thirty-Seventh AAAI Conference on Artificial Intelligence, Washington DC, USA, AAAI Press, 907.

Jiang, X. Y., X. Xiong, W. L. Wang, X. L. Ye, X. Chen, Y. H. Wang, and F. J. Zhang, 2025: An Improved Interpolation Algorithm for Surface Meteorological Observations via Fuzzy Adaptive Optimisation Fusion. Atmosphere, 16(7), 844, doi: 10.3390/atmos16070844.

Ke, G. L., Q. Meng, T. Finley, T. F. Wang, W. Chen, W. D. Ma, Q. W. Ye, and T.-Y. Liu, 2017: LightGBM: A highly efficient gradient boosting decision tree. Proceedings of the 31st International Conference on Neural Information Processing Systems, Long Beach, California, USA, Curran Associates Inc., 3149–3157.

Keune, J., F. Di Giuseppe, C. Barnard, E. D. da Costa, and F. Wetterhall, 2025: ERA5–Drought: Global drought indices based on ECMWF reanalysis. Sci. Data, 12(1), 616. doi: 10.1038/s41597-025-04896-y.

King, M. D., S. Platnick, W. P. Menzel, S. A. Ackerman, and P. A. Hubanks, 2013: Spatial and Temporal Distribution of Clouds Observed by MODIS Onboard the Terra and Aqua Satellites. IEEE Transactions on Geoscience and Remote Sensing, 51(7), 3826 – 3852. doi: 10.1109/TGRS.2012.2227333.

Levy, R. C., S. Mattoo, L. A. Munchak, L. A. Remer, A. M. Sayer, F. Patadia, and N. C. Hsu, 2013: The Collection 6 MODIS aerosol products over land and ocean. Atmos. Meas. Tech., 6(11), 2989–3034. doi: 10.5194/amt-6-2989-2013.

Li, B., X. F. Shi, Y. P. Liu, L. Lu, G. L. Wang, S. Thapa, X. Z. Sun, D. L. Fu, K. Wang, and H. Qi, 2020: Long-term characteristics of criteria air pollutants in megacities of Harbin-Changchun megalopolis, Northeast China: Spatiotemporal variations, source analysis, and meteorological effects. Environ. Pollut., 267, 115441. doi: 10.1016/j.envpol.2020.115441.

Li, F. X., J. Feng, H. Yan, G. Y. Jin, F. Yang, F. N. Sun, D. P. Jin, and Y. Li, 2023: Dynamic Graph Convolutional Recurrent Network for Traffic Prediction: Benchmark and Solution. ACM Trans. Knowl. Discov. Data, 17(1), 1–21. doi: 10.1145/3532611.

Li, T. S., X. Huang, Q. Z. Zhang, X. F. Wang, X. F. Wang, A. B. Zhu, Z. L. Wei, X. Y. Wang, H. L. Wang, J. Q. Chen, M. Li, Q. Wang, and W. X. Wang, 2025: Machine learning-guided integration of fixed and mobile sensors for high resolution urban $PM_{2.5}$ mapping. npj Climate and Atmospheric Science, 8, 95. doi: 10.1038/s41612-025-00984-3.

Liang, A. B., X. G. Jiang, Y. Sun, X. H. Shi, and K. Li, 2024: Bi-MAMBA+: Bidirectional MAMBA for time series forecasting. arXiv e-prints, arXiv:2404.15772, doi:10.48550/arXiv.2404.15772.

Luo, D. H., and X. Wang, 2024: ModernTCN: A Modern Pure Convolution Structure for General Time Series Analysis. The Twelfth International Conference on Learning Representations, Vienna, Austria, OpenReview.net., 5228.

Luo, Y., S. Liu, L. N. Che, and Y. Yu, 2021: Analysis of temporal spatial distribution characteristics of $PM_{2.5}$ pollution and the influential meteorological factors using Big Data in Harbin, China. J. Air Waste Manag. Assoc., 71(8), 964 – 973. doi: 10.1080/10962247.2021.1902423.

Meng, C., T. H. Cheng, F. W. Bao, X. F. Gu, J. Wang, X. Zuo, and S. Y. Shi, 2020: The Impact of Meteorological Factors on Fine Particulate Pollution in Northeast China. Aerosol Air Qual. Res., 20, 1618–1628. doi: 10.4209/aaqr.2019.10.0534.

Mu, M., F. F. Zhou, and H. L. Wang, 2009: A Method for Identifying the Sensitive Areas in Targeted Observations for Tropical Cyclone Prediction: Conditional Nonlinear Optimal Perturbation. Monthly Weather Review, 137(5), 1623–1639. doi: 10.1175/2008MWR$^2$640.1.

Mucha, W., and A. Mainka, 2026: Exposure to nitrogen dioxide ($NO_2$) emitted from traffic-related sources: Review. Appl. Sci., 16, 859, doi: 10.3390/app16020859.

Hemamalini, R. R., R. Vinodhini, B. Shanthini, P. Partheeban, M. Charumathy, and K. Cornelius, 2022: Air quality monitoring and forecasting using smart drones and recurrent neural network for sustainable development in Chennai city. Sustainable Cities and Society, 85, 104077. doi: 10.1016/j.scs.2022.104077.

Reichstein, M., G. Camps-Valls, B. Stevens, M. Jung, J. Denzler, N. Carvalhais, and Prabhat, 2019: Deep learning and process understanding for data-driven Earth system science. Nature, 566, 195–204. doi: 10.1038/s41586-019-0912-1.

Rupakheti, D., X. F. Yin, M. Rupakheti, Q. G. Zhang, P. Li, M. Rai, and S. C. Kang, 2021: Spatio-temporal characteristics of air pollutants over Xinjiang, northwestern China. Environmental Pollution, 268, 115907. doi: 10.1016/j.envpol.2020.115907.

Vandal, T., E. Kodra, and A. R. Ganguly, 2019: Intercomparison of machine learning methods for statistical downscaling: the case of daily and extreme precipitation. Theoretical and Applied Climatology, 137(1), 557–570. doi: 10.1007/s00704-018-2613-3.

Wang, S. Y., R. Song, Z. W. Xu, M. S. Chen, G. L. Di Tanna, L. Downey, S. Jan, and L. Si, 2024: The costs, health and economic impact of air pollution control strategies: a systematic review. Global Health Research and Policy, 9(1), 30. doi: 10.1186/s41256-024-00373-y.

Wang, T., P. C. Wang, N. Theys, D. Tong, F. Hendrick, Q. Zhang, and M. Van Roozendael, 2018: Spatial and temporal changes in $SO_2$ regimes over China in the recent decade and the driving mechanism. Atmos. Chem. Phys., 18, 18063–18078, doi: 10.5194/acp-18-18063-2018.

Wei, J., Z. Q. Li, A. Lyapustin, J. Wang, O. Dubovik, J. Schwartz, L. Sun, C. Li, S. Liu, and T. Zhu, 2023: First close insight into global daily gapless 1 km $PM_{2.5}$ pollution, variability, and health impact. Nature Communications, 14(1), 8349. doi: 10.1038/s41467-023-43862-3.

Wilczak, J. M., E. Akish, A. Capotondi, and G. P. Compo, 2024: Evaluation and Bias Correction of the ERA5 Reanalysis over the United States for Wind and Solar Energy Applications. Energies, 17(7), 1667. doi: 10.3390/en17071667.

Wu, Z. H., S. R. Pan, G. D. Long, J. Jiang, and C. Q. Zhang, 2019: Graph wavenet for deep spatial-temporal graph modeling. Proceedings of the 28th International Joint Conference on Artificial Intelligence, Macao, China, AAAI Press, 1907–1913.

Xia, Y., W. He, Q. Huang, G. Y. Yin, W. B. Liu, and H. Y. Zhang, 2024: CRformer: Multi-modal data fusion to reconstruct cloud-free optical imagery. International Journal of Applied Earth Observation and Geoinformation, 128, 103793. doi: 10.1016/j.jag.2024.103793.

Xie, Y. L., H. Han, and J. Liu, 2025: Spatial and seasonal variations and trends in carbon monoxide over China during 2013 – 2022. Atmos. Environ., 350, 121163, doi: 10.1016/j.atmosenv.2025.121163.

Yang, B., K. M. Zhang, W. D. Xu, S. J. Zhang, S. Batterman, R. W. Baldauf, P. Deshmukh, R. Snow, Y. Wu, Q. Zhang, Z. H. Li, and X. Wu, 2018: On-Road Chemical Transformation as an Important Mechanism of $NO_2$ Formation. Environ. Sci. Technol., 52(8), 4574 – 4582. doi:10.1021/acs.est.7b05648.

Yang, J., D. M. Yan, Z. L. Yu, Z. N. Wu, H. L. Wang, W. M. Liu, S. M. Liu, and Z. Yuan, 2024: NDVI variations of different terrestrial ecosystems and their response to major driving factors on two side regions of the Hu-Line. Ecological Indicators, 159, 111667. doi: 10.1016/j.ecolind.2024.111667.

Yao, X. F., T. S. Han, Z. X. Yang, X. H. Zhang, and L. Pei, 2025: Integrated Modeling of Composition-Resolved Source Apportionment and Dynamic Projection for Ozone Pollution in Datong. Toxics, 13(8), 666. doi: 10.3390/toxics13080666.

Zhang, H., W. T. Guo, R. P. Wang, X. J. Wang, W. X. Shan, and Z. L. Yao, 2025: Impacts of meteorology and precursor emission change on $PM_{2.5}$ and $O_3$ and identification of synergistic emission reduction pathway: A case of combined pollution event in Beijing, China. Environmental Pollution, 368, 125704, doi: 10.1016/j.envpol.2025.125704.

Zhang, S. Y., B. Guo, A. L. Dong, J. He, Z. P. Xu, and S. X. Chen, 2017: Cautionary tales on air-quality improvement in Beijing. Proceedings of the Royal Society A: Mathematical, Physical and Engineering Sciences, 473(2205), 20170457. doi: 10.1098/rspa.2017.0457.

Zhang, X., and C. Cheng, 2022: Temporal and Spatial Heterogeneity of $PM_{2.5}$ Related to Meteorological and Socioeconomic Factors across China during 2000 – 2018. International Journal of Environmental Research and Public Health, 19(2), 707, doi: 10.3390/ijerph19020707.

Zhang, X. Y., W. Y. Xu, X. R. Song, X. Q. Duan, X. Q. Peng, W. L. Lin, G. Zhao, G. Zhang, X. B. Xu, and J. L. Jin, 2025: Cross-Regional Horizontal and Vertical Transport Pathways of Carbon Monoxide and Its Impact on Air Pollution in the Tibetan Plateau. J. Geophys. Res. Atmos., 130, e2024JD041859. doi: 10.1029/2024JD041859.

Zhou, H. Y., S. H. Zhang, J. Q. Peng, S. Zhang, J. X. Li, H. Xiong, and W. C. Zhang, 2021: Informer: Beyond Efficient Transformer for Long Sequence Time-Series Forecasting. Proceedings of the AAAI Conference on Artificial Intelligence, held virtually, AAAI Press, 35, 11106–11115.

Zhu, X., Y. T. Xiong, M. Wu, G. Z. Nie, B. Zhang, and Z. H. Yang, 2023: Weathe$R^2$K: A Multivariate Spatio-Temporal Benchmark Dataset for Meteorological Forecasting Based on Real-Time Observation Data from Ground Weather Stations. Proceedings of The 26th International Conference on Artificial Intelligence and Statistics, Valencia, Spain, PMLR, 206, 2704–2722.